%% file: root.tex
\documentclass[letterpaper, 10pt, conference]{cssconf}
\usepackage[pdftex]{graphicx}
\usepackage{amsmath,amsfonts,amssymb}
\usepackage{mathtools}
\usepackage{times}
\usepackage{float}
\usepackage{multirow}
\usepackage{paralist, tabularx}
\usepackage{hyperref}
\usepackage{algorithm}
\usepackage{algpseudocode}
\usepackage[normalem]{ulem}
\usepackage{cite}
\usepackage{color}
\usepackage{booktabs}
\usepackage{tabularx}
\usepackage{makecell}
\usepackage{epsfig}
\usepackage{booktabs}      
\usepackage{siunitx}       
\usepackage{colortbl}
\usepackage{mwe}
\usepackage{tikz}
\usetikzlibrary{arrows.meta, positioning, calc}

\tikzset{
  block/.style = {
    draw,
    thick,
    rectangle,
    minimum height=1.2cm,
    minimum width=2.0cm,
  },
  sum/.style = {
    draw,
    thick,
    circle,
    minimum size=8mm,
    node distance=2cm,
  },
  input/.style  = {coordinate},
  output/.style = {coordinate},
  >=Latex,
  line/.style = {thick},
}

\usepackage{pgf}

\usepackage{multirow}
\usepackage[dvipsnames]{xcolor}
\usepackage{soul}

\newtheorem{theorem}{Theorem}
\newtheorem{remark}{Remark}
\newtheorem{lemma}{Lemma}

\newtheorem{definition}{Definition}
\newtheorem{assumption}{Assumption}

\IEEEoverridecommandlockouts 
\title{\LARGE \bf
Constrained Torque-Level Formation Control of Differential-Drive Wheeled Mobile Robots via Consensus-Based Feedback Linearised MPC
}

\author{Faisal Lawan, Weishu Zhan, Wei Pan, Joaquin Carrasco
\thanks{W. Zhan and W. Pan are with the Department of Computer Science, The University of Manchester, M13 9PL, United Kingdom.}
\thanks{F. Lawan and J. Carrasco are with the Department of Electrical and Electronic Engineering, The University of Manchester, M13 9PL, United Kingdom, (email: \texttt{faisal.lawan@manchester.ac.uk})}
}

\begin{document}
\maketitle
\thispagestyle{empty}
\pagestyle{empty}

\begin{abstract}
    This paper studies distributed formation control for differential-drive wheeled mobile robots at the torque level. Using dynamic feedback linearisation and consensus-based model predictive control (MPC), each agent solves a receding-horizon programme that enforces decentralised bounds on wheel torques and wheel speeds while tracking a virtual-centre-based formation reference. Because the exact feedback-linearisation map makes the ideal constraints non-convex, we introduce a conservative inner approximation whose online solution is a second-order cone programme (SOCP); predicted stages share auxiliary variables that encode the geometry of the inner admissible set. Recursive feasibility and regional asymptotic stability of the formation error are established on an explicitly characterised set of initial conditions, without adding a hard terminal constraint to the optimiser; instead, we obtain a stabilising terminal weight from offline linear matrix inequalities certifying a regional sector bound, and the radial projection of the unconstrained stabilising law onto the SOCP $\|\boldsymbol{\xi}\|_2$ bound is used only when constructing feasible candidate input sequences in the analysis.

    A simulation campaign compares the proposed SOCP controller with nonlinear MPC, linear MPC, and a non-convex feedback-linearised MPC baseline in five obstacle-rich scenarios. The convex controller achieves mean ECOS solve times of about $1.06$\,ms (roughly $19.7\times$ and $38\times$ faster than the non-convex FLMPC and NMPC implementations in our tests), formation settling times between those of NMPC and the non-convex benchmark, and the lowest root-mean-square torque-ripple metric among all methods, illustrating a favourable computation-versus-conservatism trade-off for real-time decentralised formation tracking.
\end{abstract}

\input{section/Introduction}
\input{section/Problem_Formulation}
\input{section/Controller_Design}
\input{section/Terminal_Constraint_Set_Design}
\input{section/SOCP_Reformulation_and_Main_Results}
\input{section/Simulation_Results}
\input{section/Conclusion}
\bibliographystyle{IEEEtran}
\bibliography{ref}
\input{section/Appendix}

\end{document}

%% file: section/Introduction.tex
\section{Introduction}
    \par The art of coordinating multiple autonomous robots to perform tasks collectively is a cornerstone of modern robotics, with applications spanning logistics~\cite{wurman_coordinating_2008}, surveillance~\cite{beard_decentralized_2006}, and environmental monitoring~\cite{zhang_multi-auv_2022}. A critical capability for these multi-robot systems is formation control: steering a group of robots to achieve and maintain a desired geometric pattern while navigating through an environment~\cite{oh_survey_2015}. For differential-drive wheeled mobile robots (WMRs), this problem is complicated by non-integrable velocity constraints and hard bounds on wheel torques and speeds; Brockett's theorem further rules out smooth, time-invariant stabilisation to a fixed configuration~\cite{stern_brocketts_2002,khalil_nonlinear_2002}. Designing decentralised, constraint-aware controllers that remain tractable online while providing formal guarantees on feasibility and stability is therefore still an important open challenge~\cite{cao_overview_2013}.

    \par Classical formation designs illustrate a recurring trade-off between simplicity and analytical rigour. Leader--follower architectures can amplify tracking errors along the chain~\cite{oh_survey_2015}; virtual-structure ideas may rely on coordination variables that are difficult to realise with purely local information~\cite{lewis_high_1997}; behaviour-based methods are flexible in cluttered environments but seldom come with Lyapunov-style certificates~\cite{balch_behavior-based_1998}. Model predictive control (MPC) offers a systematic way to encode constraints and optimise performance over a horizon. Distributed formulations extend these ideas to networks of agents~\cite{li_distributed_2020}, yet fully nonlinear MPC (NMPC) at the torque level remains computationally demanding, while linear MPC (LMPC) built on a fixed Jacobian can sacrifice fidelity whenever the closed loop wanders away from the linearisation point~\cite{nfaileh_formation_2022,zhang_toward_2025}.

    \par This paper develops a distributed, torque-level formation controller for differential-drive robots that aims to approximate NMPC-style constraint handling while preserving convexity of the online program. Building on consensus-based cooperative tracking~\cite{olfati-saber_consensus_2007} and two-stage dynamic feedback linearisation~\cite{sastry_nonlinear_1999}, we lift the formation-error dynamics to a synthetic double integrator on which a distributed MPC problem is posed directly in wheel torques, rather than on a purely kinematic abstraction~\cite{tiriolo_feedback_2024,simon_nonlinear_2013,kamel_linear_2015}. The resulting ideal constraints are generally non-convex in the optimisation variables; we replace them by a conservative second-order cone programme (SOCP) inner approximation that remains compatible with fast interior-point solvers. Stability is certified without imposing a hard terminal set on the receding horizon: offline linear matrix inequalities (LMIs) with a regional sector bound~\cite{hu_lin_actuator_saturation_2001} yield a control Lyapunov terminal weight, and the radial projection of the unconstrained stabilising law onto the SOCP $\|\boldsymbol{\xi}\|_2$ bound is invoked only in the analysis of the shifted candidate sequence~\cite{mayne_constrained_2000,limon_enlarging_2005}.

    \par The contributions of the manuscript are therefore threefold: (1)~a decentralised torque-level MPC formulation on feedback-linearised double-integrator dynamics, with explicit wheel-speed limits encoded using zeroing control barrier inequalities at the current stage; (2)~an SOCP representation that inner-approximates the state-dependent torque and predicted modified-error constraints while retaining recursive feasibility and regional stability of the consensus error; and (3)~a simulation study comparing the proposed convex controller with NMPC, LMPC, and a non-convex feedback-linearised MPC baseline across obstacle-rich scenarios, highlighting run-time and smoothness trade-offs.

%% file: section/Problem_Formulation.tex
\section{Problem Formulation}
        \par This section formalises the problem of distributed formation control for a team of $n$ differential-drive WMRs. 
    
    \subsection{Notation}
        \par $\mathbb{R}$ and $\mathbb{R}^{n \times m}$ denote the reals and the space of real ${n\times m}$ matrices; boldface denotes vectors and matrices. $\mathbf{I}_n$ is the $n\times n$ identity matrix; $\|\cdot\|_2$ is the Euclidean norm and $\|\mathbf{x}\|_{\mathbf{Q}}^2 = \mathbf{x}^\top\mathbf{Q}\mathbf{x}$. For vectors $(\mathbf{x}, \mathbf{y}) \coloneqq [\mathbf{x}^\top, \mathbf{y}^\top]^\top$, $[d] \coloneqq \{1, \dots, d\}$, and $\mathbb{N}\coloneqq\{0,1,2,\ldots\}$. For horizon sampling $\delta_t$, $(\cdot)_{l\mid k}$ marks prediction step $l$ from time $k$.
    
    \subsection{Preliminaries}
        \begin{definition}[\textbf{Graph Theory}~\cite{olfati-saber_consensus_2007}]
            The communication network is a directed graph $\mathcal{G} = (\mathcal{V}, \mathcal{E}, \mathcal{A})$, where $\mathcal{V} = [n]$ is the set of robots, $\mathcal{E} \subseteq \mathcal{V} \times \mathcal{V}$ is the set of communication links, and $\mathcal{A} = [a_{ij}] \in \mathbb{R}^{n \times n}$ is the weighted adjacency matrix. An edge $(j, i) \in \mathcal{E}$ implies that robot $i$ receives information from robot $j$. The graph Laplacian is $\boldsymbol{\mathcal{L}} = \boldsymbol{\mathcal{D}} - \mathcal{A}$, where $\boldsymbol{\mathcal{D}} = \operatorname{diag}(\mathbf{d})$ is the in-degree matrix and $d_i = \sum_{j=1}^{n} a_{ij}$. A virtual centre (indexed by $0$) provides a reference trajectory to a subset of followers, and is defined by the pinning matrix $\boldsymbol{\mathcal{B}} = \operatorname{diag}(\mathbf{b})$, where $b_i > 0$ if robot $i$ communicates with the virtual centre.
        \end{definition}
    
    \subsection{System Dynamics}
        \par We consider a team of $n$ identical differential-drive WMRs, whose dynamics are derived using a Lagrangian formulation \cite{siegwart_introduction_2004}. The configuration of robot $i \in \mathcal{V}$ is denoted by $\mathbf{q}_i \triangleq (x_{c, i}, y_{c, i}, \theta_i) \in \mathbb{R}^2 \times \Theta$, where $(x_{c, i}, y_{c, i})$ is the Cartesian position of the tracked point on the robot, and $\theta_i$ is the robot's heading, with $\Theta \triangleq (-\pi, \pi]$.
        
        \par The reduced-order wheel dynamics, derived via projecting the Lagrangian system onto the Pfaffian constraint manifold, are:
        \begin{equation}\label{eq:wheel_dynamics}
            \overline{\mathbf{M}}(\mathbf{q}_i)\ddot{\boldsymbol{\Phi}}_i + \overline{\mathbf{C}}(\mathbf{q}_i, \dot{\mathbf{q}}_i)\dot{\boldsymbol{\Phi}}_i = \overline{\mathbf{B}}_{\mathrm{sys}}\boldsymbol{\tau}_i,
        \end{equation}
        where $\dot{\boldsymbol{\Phi}}_i(t) \in \mathbb{R}^2$ is the wheel-velocity vector and $\boldsymbol{\tau}_i(t) \in \mathbb{R}^2$ is the motor-torque vector, which are physically constrained as $\dot{\boldsymbol{\Phi}}_{\mathrm{lb}} \leq \dot{\boldsymbol{\Phi}}_i \leq \dot{\boldsymbol{\Phi}}_{\mathrm{ub}}$ and $\boldsymbol{\tau}_{\mathrm{lb}} \leq \boldsymbol{\tau}_i \leq \boldsymbol{\tau}_{\mathrm{ub}}$. The matrices $\overline{\mathbf{M}}: \mathbb{R}^3 \to \mathbb{R}^{2\times 2}$, $\overline{\mathbf{C}}: \mathbb{R}^3\times \mathbb{R}^3 \to \mathbb{R}^{2\times 2}$, and $\overline{\mathbf{B}}_{\mathrm{sys}} \in \mathbb{R}^{2\times 2}$ represent the modified inertia matrix, Coriolis matrix, and input map, respectively. For identical drive motors, the input mapping is trivially nonsingular, $\overline{\mathbf{B}}_{\mathrm{sys}} = \mathbf{I}_2$. Defining the full state $\mathbf{x}_i = (\mathbf{q}_i, \dot{\boldsymbol{\Phi}}_i) \in \mathbb{X}$, where $\mathbb{X} \coloneqq \{\mathbf{x} \in \mathbb{R}^5 :  \dot{\boldsymbol{\Phi}}_{\mathrm{lb}} \leq \dot{\boldsymbol{\Phi}} \leq \dot{\boldsymbol{\Phi}}_{\mathrm{ub}} \}$, the system can be expressed in the following control-affine form:
        \begin{equation*}
            \dot{\mathbf{x}}_i = \mathbf{f}(\mathbf{x}_i) + \mathbf{g}(\mathbf{x}_i)\boldsymbol{\tau}_i,
        \end{equation*}
        where $\mathbf{f} : \mathbb{R}^2 \times \Theta \times \mathbb{R}^2 \to \mathbb{R}^5$, $\mathbf{g} : \mathbb{R}^2 \times \Theta \times \mathbb{R}^2 \to \mathbb{R}^{5 \times 2}$, $\boldsymbol{\tau}_i \in \mathbb{U}$, and $\mathbb{U} \coloneqq \{\boldsymbol{\tau} \in \mathbb{R}^2 :  \boldsymbol{\tau}_{\mathrm{lb}} \leq \boldsymbol{\tau} \leq \boldsymbol{\tau}_{\mathrm{ub}} \}$.
    
    \subsection{Formation Control Objective}
        \par The control objective is to design distributed torque inputs $\boldsymbol{\tau}_i$ that drive the consensus-based formation error to zero. Let $\boldsymbol{\Delta}_i(t) \in \mathbb{R}^2$ be the desired displacement of robot $i$ from the virtual centre's trajectory $\mathbf{P}_{\mathrm{vc}}(t) \in \mathbb{R}^2$. Henceforth, we shall drop the arguments of the functions $\mathbf{P}_{\mathrm{vc}}(t)$ and $\boldsymbol{\Delta}_i(t)$ for notational simplicity; however, these are still functions of time and shall be treated as such. The consensus-based formation error for robot $i$ is
        \begin{equation*}
        \begin{aligned}
            \mathbf{e}_i &= b_i\bigl((\mathbf{P}_i - \boldsymbol{\Delta}_i) - \mathbf{P}_{\mathrm{vc}}\bigr) \\
            &\quad + \sum_{j \in \mathcal{N}_i} a_{ij}\bigl((\mathbf{P}_i - \boldsymbol{\Delta}_i) -
            (\mathbf{P}_j - \boldsymbol{\Delta}_j)\bigr),
        \end{aligned}
        \end{equation*}
        where $\mathcal{N}_i$ is the set of neighbours of robot $i$. This rewrites compactly as an affine transformation:
        \begin{equation}\label{eq:error_compact}
            \mathbf{e}_i(t) = \mathbf{h}_i(t) + g_i \mathbf{P}_i(t),
        \end{equation}
        where $g_i = d_i + b_i$ is the effective coupling weight for robot $i$, and $\mathbf{h}_i(t) = -b_i(\mathbf{P}_{\mathrm{vc}} + \boldsymbol{\Delta}_i) - \sum_{j \in \mathcal{N}_i} a_{ij}(\mathbf{P}_j - \boldsymbol{\Delta}_j + \boldsymbol{\Delta}_i)$ aggregates the time-varying trajectory signals of neighbours and the virtual centre.

        \par Stacking all robot positions into $\mathbf{P} = [\mathbf{P}_1, \dots, \mathbf{P}_n] \in \mathbb{R}^{2\times n}$ and displacements into $\boldsymbol{\Delta} = [\boldsymbol{\Delta}_1, \dots, \boldsymbol{\Delta}_n] \in \mathbb{R}^{2\times n}$, the global formation error of all robots can be written compactly as:
        \begin{equation}\label{eq:formation_error}
            \mathbf{e} = (\mathbf{P} - \boldsymbol{\Delta})\boldsymbol{\mathcal{H}}^\top - \mathbf{P}_{\mathrm{vc}}(\mathbf{1}_{n}^\top \boldsymbol{\mathcal{B}}),
        \end{equation}
        where $\boldsymbol{\mathcal{H}} = \boldsymbol{\mathcal{L}} + \boldsymbol{\mathcal{B}}$ is the modified graph Laplacian. 
        
        \subsection{Assumptions}
            \begin{assumption} \label{assum:communication} $\mathcal{G}$ contains a directed spanning tree rooted at the virtual centre, ensuring $\boldsymbol{\mathcal{H}}$ is nonsingular. \end{assumption}
            
            \begin{assumption} \label{assum:static_network} Communication is static, lossless, and instantaneous; states $\mathbf{x}_i$ are perfectly observable. \end{assumption}
            
            \begin{assumption} \label{assum:bounded_reference} Trajectories $t \mapsto (\mathbf{P}_{\mathrm{vc}}, \dot{\mathbf{P}}_{\mathrm{vc}}, \ddot{\mathbf{P}}_{\mathrm{vc}})$ and $t \mapsto (\boldsymbol{\Delta}_i, \dot{\boldsymbol{\Delta}}_i, \ddot{\boldsymbol{\Delta}}_i)$ are predefined and bounded. In addition, the virtual centre's heading signal \(\alpha_{\mathrm{vc}}(t)\in \Theta \) and its derivative \(\dot\alpha_{\mathrm{vc}}(t) \in \mathbb{R}\) are assumed to be predefined and bounded. \end{assumption}
            
            \begin{assumption} \label{assum:well-posed_params} The robot's geometric parameters $D$, $b$, and $r$ are positive. (See Fig.~\ref{fig: Robot Specification}) \end{assumption}
            
            \begin{assumption} \label{assum:const_vel} Over the finite prediction horizon ($l \in [N-1],\, N > 1$), each agent approximates the predicted neighbour velocities using a zero-order hold:
            \[
                \dot{\mathbf{P}}_j(k + l \mid k) = \dot{\mathbf{P}}_j(k), \quad l = 1, \dots, N-1.
            \]
            \end{assumption}
            
            \begin{remark}
                Freezing predicted neighbour velocities at time $k$ (Assumption~\ref{assum:const_vel}) decouples each local OCP so that agent $i$ does not propagate $j$'s future acceleration through~\eqref{eq:error_compact}. The horizon length and the sampling period then trade off the frequency of neighbour-information updates against the error introduced by holding $\dot{\mathbf{P}}_j(k{+}l\mid k)$ fixed for $l\ge 1$.
            \end{remark}

    \pgfdeclareimage[width=0.40\textwidth]{robot_specification}{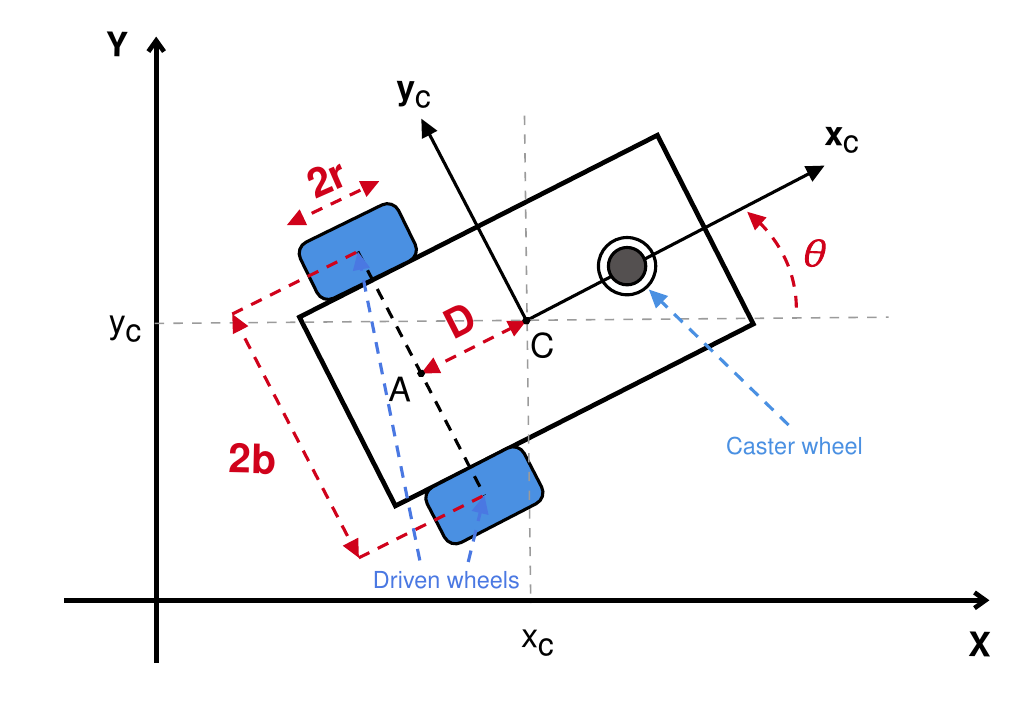}
    \begin{figure}[ht]
        \centering
        \begin{minipage}{0.40\textwidth}
            \centering
            \pgfuseimage{robot_specification}
        \end{minipage}
        \caption{Robot Model. The tracked point $[x_c, y_c]^\top$ is offset by a distance $D$ from the wheel axle centre. $b$ is half of the wheel axle's length, and the wheel radius is $r$.}
        \label{fig: Robot Specification}
        \vspace{-0.5em}
    \end{figure}

%% file: section/Controller_Design.tex
\section{Controller Design}
    \par Our architecture has two components: a feedback linearisation layer that algebraically transforms the complex nonlinear robot dynamics into a simpler, linear representation, and a high-level distributed NMPC that computes optimal torque commands based on this linearised model.

    \subsection{Feedback Linearisation}
        \par The nonlinear mapping from the motor torques $\boldsymbol{\tau}_i$ to the robot's Cartesian position $\mathbf{P}_i$ has a relative degree of two. For simplicity and interpretability, we employ a two-stage input-output feedback linearisation \cite{khalil_nonlinear_2002, sastry_nonlinear_1999}.
        
        \par \textbf{Stage 1: Actuator Linearisation.} We select the physical torque input to cancel the state-dependent nonlinearities in~\eqref{eq:wheel_dynamics}:
        \begin{equation}\label{eq:stage1}
            \boldsymbol{\tau}_i = \overline{\mathbf{B}}_{\mathrm{sys}}^{-1}\left( \overline{\mathbf{M}}(\mathbf{q}_i) \boldsymbol{\nu}_i + \overline{\mathbf{C}}(\mathbf{q}_i, \dot{\mathbf{q}}_i) \dot{\boldsymbol{\Phi}}_i \right), 
        \end{equation}
        yielding the linear relationship $\ddot{\boldsymbol{\Phi}}_i = \boldsymbol{\nu}_i$, where $\boldsymbol{\nu}_i \in \mathbb{R}^2$ can be physically interpreted as the wheel accelerations. Since $\overline{\mathbf{B}}_{\mathrm{sys}} = \mathbf{I}_2$ for the considered robot platform, this inversion is trivially well-defined.
        
        \par \textbf{Stage 2: Error Linearisation.} The formation error has a relative degree of two with respect to $\boldsymbol{\nu}_i$. Differentiating $\mathbf{e}_i$ twice yields $\ddot{\mathbf{e}}_i = \mathbf{f}_e(\mathbf{x}_i, t) + \mathbf{g}_e(\mathbf{x}_i)\boldsymbol{\nu}_i$, where $\mathbf{f}_e: \mathbb{X} \times \mathbb{R} \to \mathbb{R}^2$ is a function of the system state and the reference trajectories, and $\mathbf{g}_e: \mathbb{X} \to \mathbb{R}^{2\times 2}$ is the decoupling matrix. Selecting the control law
        \begin{equation}\label{eq:stage2_law}
            \boldsymbol{\nu}_i = \mathbf{g}_e(\mathbf{x}_i)^{-1}\left(-\mathbf{f}_e(\mathbf{x}_i, t) + \boldsymbol{\xi}_i\right),
        \end{equation}
        achieves a linear, decoupled double-integrator $\ddot{\mathbf{e}}_i = \boldsymbol{\xi}_i$, where $\boldsymbol{\xi}_i \in \mathbb{R}^2$ is the virtual acceleration input.

        \begin{lemma}\label{lemma:valid_linearisation}
            Under Assumptions~\ref{assum:communication} and~\ref{assum:well-posed_params}, the decoupling matrix $\mathbf{g}_e(\mathbf{x}_i)$ is nonsingular $\forall\ \mathbf{x}_i \in \mathbb{X}$.
        \end{lemma}
        \begin{proof}
            See Section~\ref{subsec:appendix_A}.
        \end{proof}
        
        \par Defining the linear error state as $\boldsymbol{\eta}_i = (\mathbf{e}_i, \dot{\mathbf{e}}_i) \in \mathbb{R}^4$, the dynamics under zero-order hold (ZOH) discretisation with sampling period $\delta_t > 0$ become:
        \begin{equation}\label{eq:linear_error_dynamics}
            \boldsymbol{\eta}_{i,k+1} = \hat{\mathbf{H}} \boldsymbol{\eta}_{i,k} + \hat{\mathbf{G}} \boldsymbol{\xi}_{i,k},
        \end{equation}
        where $\hat{\mathbf{H}} \in \mathbb{R}^{4\times 4}$ and $\hat{\mathbf{G}} \in \mathbb{R}^{4\times 2}$.
        This linear model serves as the prediction model for the NMPC.

        \begin{assumption}\label{assum:CT_DT_stability}
            The sampling period $\delta_t > 0$ is sufficiently small such that asymptotic stability of the discrete-time closed-loop system under ZOH implies asymptotic stability of the corresponding continuous-time closed-loop system.
        \end{assumption}

        \begin{remark}
            Assumption~\ref{assum:CT_DT_stability} is standard for relating discrete-time Lyapunov certificates to the continuous-time plant under zero-order hold~\cite{nesic_sufficient_1999}.
        \end{remark}

    \subsection{Distributed NMPC Formulation}\label{sec:nonconvex_problem}
        \par At each time step $k$, every robot $i$ solves a finite-horizon optimal control problem (OCP) to find a sequence of control inputs $\boldsymbol{\Xi}_{i, k}^* = \{\boldsymbol{\xi}_{i, 0|k}^*, \dots, \boldsymbol{\xi}_{i, N-1|k}^*\}$ that minimises a cost function over a prediction horizon. The cost function to be minimised is given by the following:
        \begin{equation}
            J_i(\boldsymbol{\eta}_{i, 0\mid k}, \boldsymbol{\Xi}_{i, k}) = \ell_f(\boldsymbol{\eta}_{i, N|k}) + \sum_{l=0}^{N-1} \ell_s(\boldsymbol{\eta}_{i, l|k}, \boldsymbol{\xi}_{i, l|k}). \label{eq:cost_function}
        \end{equation}
    
        \par Given the initial error state $\boldsymbol{\eta}_{i, 0\mid k} = \boldsymbol{\eta}_i(t_k)$, robot $i$ solves the following OCP, denoted Problem P($i$):
        \begin{subequations}\label{eq:nonconvex_OCP}
            \begin{equation}
                \boldsymbol{\Xi}_{i, k}^* = \arg \min_{\boldsymbol{\Xi}_{i, k}} \quad J_i(\boldsymbol{\eta}_{i, 0\mid k}, \boldsymbol{\Xi}_{i, k})
            \end{equation}
            \text{s.t.}
            \begin{align}
                & \boldsymbol{\eta}_{i, l+1|k} = \hat{\mathbf{H}}\boldsymbol{\eta}_{i, l|k} + \hat{\mathbf{G}}\boldsymbol{\xi}_{i, l|k}, \quad \forall\, l \in [0, N-1], \label{eq:model_prediction} \\
                & (\mathbf{x}_{i, l|k}, \boldsymbol{\tau}_{i, l|k}) \in (\mathbb{X}  \times \mathbb{U}), \quad \forall\, l \in [0, N-1].
            \end{align}
        \end{subequations}
        The stage cost $\ell_s(\boldsymbol{\eta}, \boldsymbol{\xi}) = \|\boldsymbol{\eta}\|_\mathbf{Q}^2 + \|\boldsymbol{\xi}\|_\mathbf{U}^2$ penalises formation error and control effort, with weighting matrices $\mathbf{Q} \in \mathbb{R}^{4\times 4}, \mathbf{Q} \succ 0$ and $\mathbf{U} \in \mathbb{R}^{2\times 2}, \mathbf{U} \succ 0$. The terminal cost $\ell_f(\boldsymbol{\eta}) = \|\boldsymbol{\eta}\|_\mathbf{P}^2$, with $\mathbf{P} \in \mathbb{R}^{4\times 4}, \mathbf{P} \succ 0$ computed offline in Section~\ref{sec:terminal_constraint_design}, shapes the terminal penalty without introducing an explicit terminal set constraint here. Upon solving the OCP, only the first element of the optimal sequence, $\boldsymbol{\xi}_{i,0|k}^*$, is substituted into~\eqref{eq:stage2_law} and~\eqref{eq:stage1} to recover the corresponding wheel torque $\boldsymbol{\tau}_i(t_k)$ applied to~\eqref{eq:wheel_dynamics}. The problem is reevaluated at the next time step, $k+1$, in a receding fashion.

        \par The constraints $(\mathbf{x}_{i, l|k}, \boldsymbol{\tau}_{i, l|k}) \in \mathbb{X} \times \mathbb{U}$ are generally nonconvex in Problem~P$(i)$; Section~\ref{sec:reformulation} develops an SOCP inner approximation.

    \subsection{Stability and Feasibility}\label{subsec:stability_conditions}
        \par Recursive feasibility and closed-loop stability are analysed with the standard receding-horizon Lyapunov argument~\cite{mayne_constrained_2000,limon_enlarging_2005}, using the finite-horizon optimal cost as a candidate Lyapunov function. Section~\ref{sec:reformulation} formulates Problem~\eqref{eq:SOCP_problem}, which minimises~\eqref{eq:cost_function} under the second-order cone restrictions developed there and does not impose a terminal set constraint $\boldsymbol{\eta}_{i,N|k}\in\mathcal{X}_f$ (nor an ancillary terminal minimisation). In Section~\ref{sec:terminal_constraint_design}, $\mathbf{P}$ is computed offline so that, along the prediction model~\eqref{eq:model_prediction}, the nominal terminal feedback $\boldsymbol{\xi}=\mathbf{K}\boldsymbol{\eta}$ satisfies the Lyapunov-type terminal inequality attached to that construction. Because the SOCP enforces on $\boldsymbol{\xi}_{i,l|k}$ the same Euclidean norm bound that defines the feasible set of $\pi_{\mathcal{Z}}$ in Section~\ref{sec:terminal_constraint_design}, the usual shifted-horizon candidate appends $\pi_{\mathcal{Z}}(\mathbf{K}\boldsymbol{\eta}_{i,N|k}^{*})$ as the terminal predicted input at index $l=N-1$. This extension preserves feasibility of the conic inequalities and inherits the cost decrease guaranteed offline (Appendix~\ref{subsec:appendix_B}).
        \begin{equation*}
            \tilde{\boldsymbol{\Xi}}_{i,k+1} = \{\boldsymbol{\xi}^*_{i,1|k}, \ldots, \boldsymbol{\xi}^*_{i,N-1|k},
            \pi_{\mathcal{Z}}\!\bigl(\mathbf{K}\boldsymbol{\eta}^*_{i,N|k}\bigr)\}.
        \end{equation*}

%% file: section/Terminal_Constraint_Set_Design.tex
\section{Inner Admissible Set, Radial Projection, and Offline Terminal Weight}\label{sec:terminal_constraint_design}
    \par Designing a computationally tractable NMPC formulation directly at the torque level poses a significant challenge. The feedback-linearising map links the virtual input $\boldsymbol{\xi}_i$ to $\boldsymbol{\tau}_i$ in a nonlinear, orientation-dependent way, and naïvely enforcing physical bounds along the horizon can destroy convexity or become prohibitively expensive. We therefore adopt a conservative inner approximation of the predicted-stage feasible set~\cite{simon_nonlinear_2013}, expressed in~\eqref{eq:socp_path}. The online optimiser never evaluates the projection~\eqref{eq:radial_projection}. This map is used only when assembling shifted-horizon candidate sequences in the analysis.
    \par Separately, the terminal weight $\mathbf{P}$ in~\eqref{eq:cost_function} is computed offline by solving~\eqref{eq:lmi_offline_P}--\eqref{eq:lmi_ellipsoid}, maximising $\mathrm{trace}(\mathbf{X})$ compatible with the regional sector certificate below. When the terminal input is the radial projection~\eqref{eq:radial_projection} of $\mathbf{K}=\mathbf{Y}\mathbf{X}^{-1}$ and the auxiliary feedback $\mathbf{F}=\mathbf{L}\mathbf{X}^{-1}$ satisfies~\eqref{eq:lmi_ellipsoid}, the LMIs certify a control Lyapunov decrease for~\eqref{eq:model_prediction}, matching the cone geometry imposed on $\boldsymbol{\xi}_{i,l|k}$.
    
    \par Substituting~\eqref{eq:stage2_law} into~\eqref{eq:stage1}, the exact physical torque decomposes as:
    \begin{equation}\label{eq:exact_constraint}
        \boldsymbol{\tau}_i = \underbrace{\mathbf{w}(\boldsymbol{\eta}_i)^\top \mathbf{H}(\theta_i)
        \mathbf{w}(\boldsymbol{\eta}_i) \begin{bmatrix} -1 \\ 1 \end{bmatrix}}_{\boldsymbol{\tau}_{\mathrm{fb}, i}} +
        \underbrace{c_i\sigma \boldsymbol{\mu}(\theta_i) (\boldsymbol{\xi}_i - \ddot{\mathbf{h}}_i)}_{\boldsymbol{\tau}_{\mathrm{ff}, i}},
    \end{equation}
    where $\mathbf{w}(\boldsymbol{\eta}_i) = \dot{\mathbf{e}}_i(t) - \dot{\mathbf{h}}_i(t) \in \mathbb{R}^2$ represents the modified error rate based on the aggregated neighbour trajectories defined in~\eqref{eq:error_compact}. Here, $\mathbf{H}(\theta_i) = \mathbf{R}(\theta_i + \pi/4)\cdot \operatorname{diag}(\lambda_i, -\lambda_i) \cdot \mathbf{R}(\theta_i + \pi/4)^\top$, and $\boldsymbol{\mu}(\theta_i) \in \mathbb{R}^{2\times 2}$ is an orientation-dependent map from the synthetic input space to the torque space. The physical constants appearing in the constraint set are derived directly from the robot geometry and graph topology:
    \begin{align*}
        c_i &= \tfrac{r}{2b} \tfrac{1}{g_i D}, \quad \lambda_i = \tfrac{1}{2} \tfrac{J_B c}{g_i D}, \quad z_i = \tfrac{\sqrt{b^2 + D^2}}{r g_i D}, \\
        \sigma &= \sqrt{(mbD)^2 + (J_B + mD^2)^2},
    \end{align*}
    where $m$ is the robot mass and $J_B$ is the moment of inertia about the body-frame origin.
    
    \par To guarantee satisfaction of the physical constraints, expressed as $\|\boldsymbol{\tau}_i\|_\infty \leq \tau_{\max}$ and $\|\dot{\boldsymbol{\Phi}}_i\|_\infty \leq \dot{\Phi}_{\max}$, for all robot orientations $\theta_i$, we derive sufficient, $\theta$-independent conditions for the predicted stages of the MPC. At the current stage $l=0$, the optimisation enforces the exact torque expression in~\eqref{eq:exact_constraint}. For future stages $l\geq 1$, Assumption~\ref{assum:const_vel} is used in the prediction model so that the predicted acceleration term entering $\ddot{\mathbf{h}}_{i,l|k}$ is set to zero. Under this prediction approximation, applying the triangle inequality to the decomposition above and bounding the feedback term via the Rayleigh-Ritz theorem (as $\mathbf{H}(\theta_i)$ has constant eigenvalues $\pm\lambda_i$) yields $\|\boldsymbol{\tau}_{\mathrm{fb}, i}\|_\infty \leq \lambda_i \|\mathbf{w}_i\|_2^2$. Similarly, writing $\boldsymbol{\xi}_i$ in polar coordinates gives $\|\boldsymbol{\tau}_{\mathrm{ff}, i}\|_\infty \leq c_i\sigma \|\boldsymbol{\xi}_i\|_2$. A sufficient condition for the predicted-stage torque constraint is therefore:
    \begin{equation*}
        \|\boldsymbol{\xi}_i\|_2 \leq \tfrac{1}{c_i\sigma}(\tau_{\max} - \lambda_i \|\mathbf{w}_i\|_2^2),
    \end{equation*}
    which requires the precondition $\|\mathbf{w}_i\|_2^2 \leq \tau_{\max}/\lambda_i$. For the wheel velocity constraint, the kinematics yield $\|\dot{\boldsymbol{\Phi}}_i\|_\infty \leq z_i\|\mathbf{w}_i\|_2$, and hence $\|\mathbf{w}_i\|_2 \leq \dot{\Phi}_{\max}/z_i$. Combining these bounds defines the robust, heading-independent set $\mathcal{Z}_{\mathrm{inner}}$:
    \begin{align*}
        \mathcal{Z}_{\mathrm{inner}} = \big\{(\boldsymbol{\eta}_i, \boldsymbol{\xi}_i) : &
        \|\boldsymbol{\xi}_i\|_2 \leq \tfrac{1}{c_i\sigma}\!\left(\tau_{\max} - \lambda_i\|\mathbf{w}_i\|_2^2\right), \notag \\
        & \|\mathbf{w}_i\|_2 \leq w_{\mathrm{const}, i}\big\},
    \end{align*}
    where $w_{\mathrm{const}, i} := \min(\dot{\Phi}_{\max}/z_i, \sqrt{\tau_{\max}/\lambda_i})$ (for fixed $\theta_i$, feasible $\boldsymbol{\xi}_i$ form a parallelogram under $\boldsymbol{\mu}(\theta_i)$; we approximate by the largest $\theta$-independent inscribed Euclidean ball in $\boldsymbol{\xi}$-space, scaled by $c_i\sigma$, tightest when $\mathrm{atan2}(J_B + mD^2, mbD) = \pi/4$).
    
    \par At each predicted stage, the SOCP~\eqref{eq:SOCP_problem} enforces the bound~\eqref{eq:socp_path_xi} on $\|\boldsymbol{\xi}_{i,l|k}\|_2$. In the stability proof, the shifted-horizon candidate is completed by applying $\pi_{\mathcal{Z}}$ to the nominal terminal feedback $\mathbf{K}\boldsymbol{\eta}$ so that the resulting input satisfies the same inequality as in~\eqref{eq:socp_path_xi}. The offline terminal LMIs~\eqref{eq:lmi_offline_P}--\eqref{eq:lmi_ellipsoid} are constructed for that same input nonlinearity and regional sector domain, which keeps the terminal stage of the certificate consistent with the inequality solved for~$\mathbf{P}$.
    
    \par Henceforth, $R$ denotes the radius parameter in~\eqref{eq:radial_projection}, taken equal to the right-hand side of~\eqref{eq:socp_path_xi},
    \[
        R = \tfrac{1}{c_i\sigma}\bigl(\tau_{\max}-\lambda_i w_{\mathrm{const},i}^2\varsigma_{i,k}\bigr),
    \]
    where $\varsigma_{i,k}$ is the shared auxiliary variable from that constraint at the optimisation instant in question. The online SOCP does not evaluate $\pi_{\mathcal{Z}}$. Equation~\eqref{eq:radial_projection}, used only when extending shifted input sequences in Appendix~\ref{subsec:appendix_B}, is radial projection onto the closed ball $\{\boldsymbol{\xi}:\|\boldsymbol{\xi}\|_2\le R\}$:
    \begin{equation}\label{eq:radial_projection}
        \pi_{\mathcal{Z}}(\boldsymbol{\xi}) =
        \begin{cases}
            \boldsymbol{\xi}, & \|\boldsymbol{\xi}\|_2 \le R, \\[2pt]
            R \dfrac{\boldsymbol{\xi}}{\|\boldsymbol{\xi}\|_2}, & \|\boldsymbol{\xi}\|_2 > R.
        \end{cases}
    \end{equation}
    By construction $\|\pi_{\mathcal{Z}}(\boldsymbol{\xi})\|_2\le R$, matching the $2$-norm bound in~\eqref{eq:socp_path_xi} for the terminal input used in the appendix candidate.

    \par Consider $\boldsymbol{\xi}_k=\pi_{\mathcal{Z}}(\mathbf{K}\boldsymbol{\eta}_k)$ and the dead-zone map $\boldsymbol{\phi}_k = \pi_{\mathcal{Z}}(\mathbf{K}\boldsymbol{\eta}_k) - \mathbf{K}\boldsymbol{\eta}_k$. Thus $\boldsymbol{\xi}_k=\mathbf{K}\boldsymbol{\eta}_k+\boldsymbol{\phi}_k$. Because the double integrator cannot be globally exponentially stabilised under saturation, we introduce an auxiliary feedback matrix $\mathbf{F}$ to define a regional sector bound~\cite{hu_lin_actuator_saturation_2001}. Provided the state lies within a region where the auxiliary control strictly respects the $2$-norm bound, $\|\mathbf{F}\boldsymbol{\eta}_k\|_2 \le R$, a fundamental property of the projection operator onto a closed convex set yields the generalised sector inequality
    \begin{equation}\label{eq:sector}
        \boldsymbol{\phi}_k^\top \bigl(\boldsymbol{\phi}_k + (\mathbf{K} - \mathbf{F})\boldsymbol{\eta}_k\bigr) \le 0.
    \end{equation}
    To enforce a one-step decrease in the terminal cost $\ell_f(\boldsymbol{\eta})=\boldsymbol{\eta}^\top \mathbf{P}\boldsymbol{\eta}$ under the prediction model~\eqref{eq:model_prediction}, we introduce a multiplier $s>0$ and apply the S-procedure:
    \begin{multline}\label{eq:V_decrease_sproc}
        \boldsymbol{\eta}_{k+1}^\top \mathbf{P} \boldsymbol{\eta}_{k+1} - \boldsymbol{\eta}_k^\top \mathbf{P} \boldsymbol{\eta}_k
        + \boldsymbol{\eta}_k^\top \mathbf{Q} \boldsymbol{\eta}_k + \boldsymbol{\xi}_k^\top \mathbf{U} \boldsymbol{\xi}_k \\
        {}- 2 s\, \boldsymbol{\phi}_k^\top \bigl(\boldsymbol{\phi}_k + (\mathbf{K} - \mathbf{F})\boldsymbol{\eta}_k\bigr) \le 0. \hfill
    \end{multline}
    Substituting $\boldsymbol{\eta}_{k+1}= (\hat{\mathbf{H}}+\hat{\mathbf{G}}\mathbf{K})\boldsymbol{\eta}_k+\hat{\mathbf{G}}\boldsymbol{\phi}_k$, eliminating $\boldsymbol{\phi}_k$ via the S-procedure multiplier $s$, and applying Schur complements with $\mathbf{X}=\mathbf{P}^{-1}$, $\mathbf{Y}=\mathbf{K}\mathbf{X}$, $\mathbf{L}=\mathbf{F}\mathbf{X}$, and $m=s^{-1}$ yields the sufficient LMI
    \begin{equation}\label{eq:lmi_offline_P}
        \resizebox{0.93\columnwidth}{!}{$\displaystyle
        \begin{bmatrix}
        -\mathbf{X} & -(\mathbf{Y}-\mathbf{L})^\top & (\hat{\mathbf{H}}\mathbf{X}+\hat{\mathbf{G}}\mathbf{Y})^\top & \mathbf{Y}^\top & \mathbf{X}\mathbf{Q}^{1/2} \\
        -(\mathbf{Y}-\mathbf{L}) & -2m\mathbf{I}_2 & m\hat{\mathbf{G}}^\top & m\mathbf{I}_2 & \mathbf{0}_{2\times 4} \\
        \hat{\mathbf{H}}\mathbf{X}+\hat{\mathbf{G}}\mathbf{Y} & m\hat{\mathbf{G}} & -\mathbf{X} & \mathbf{0}_{4\times 2} & \mathbf{0}_{4\times 4} \\
        \mathbf{Y} & m\mathbf{I}_2 & \mathbf{0}_{2\times 4} & -\mathbf{U}^{-1} & \mathbf{0}_{2\times 4} \\
        \mathbf{Q}^{1/2}\mathbf{X} & \mathbf{0}_{4\times 2} & \mathbf{0}_{4\times 4} & \mathbf{0}_{4\times 2} & -\mathbf{I}_4
        \end{bmatrix}\preceq \mathbf{0}$}
    \end{equation}
    along with the condition bounding the auxiliary gain
    \begin{equation}\label{eq:lmi_ellipsoid}
        \begin{bmatrix}\mathbf{X} & \mathbf{L}^\top \\ \mathbf{L} & R^2 \mathbf{I}_2\end{bmatrix} \succeq \mathbf{0},
    \end{equation}
    in decision variables $(\mathbf{X}\succ 0,\,\mathbf{Y},\,\mathbf{L},\,m>0)$. The controllers are recovered as $\mathbf{K}=\mathbf{Y}\mathbf{X}^{-1}$, $\mathbf{F}=\mathbf{L}\mathbf{X}^{-1}$, and the terminal penalty as $\mathbf{P}=\mathbf{X}^{-1}$. To maximise the volume of the region where the sector bound holds and to limit terminal aggressiveness, we maximise $\mathrm{trace}(\mathbf{X})$ offline. $\mathbf{Q}^{1/2}$ is any factor with $\mathbf{Q}=(\mathbf{Q}^{1/2})^\top\mathbf{Q}^{1/2}$.

    \par In contrast to MPC schemes that enforce $\boldsymbol{\eta}_{i,N|k}\in\mathcal{X}_f$~\cite{mayne_constrained_2000,limon_enlarging_2005}, Problem~\eqref{eq:SOCP_problem} has no terminal set constraint. The domain used in Theorem~\ref{theorem:formation_stability} is the set of initial errors for which the closed loop remains feasible when the references satisfy~\eqref{eq:admissibility_conditions} for all $t\ge 0$. For each $k\in\mathbb{N}$, let
    \begin{multline}\label{eq:feasible_set_k}
        \mathcal{F}_{i,k} \coloneqq \bigl\{ \boldsymbol{\eta}\in\mathbb{R}^4 \,:\, \exists\, (\hat{\boldsymbol{\Xi}}_{i,k},\varsigma_{i,k},\vartheta_{i,k}) \\
        \text{ for which }\mathcal{P}_{\mathrm{convex}}(i)\text{ is feasible with }\boldsymbol{\eta}_{i,0|k}=\boldsymbol{\eta} \bigr\}.
    \end{multline}
    Let $(\boldsymbol{\xi}_{i,0|k}^{*},\ldots,\boldsymbol{\xi}_{i,N-1|k}^{*})$ denote any optimal input trajectory from~\eqref{eq:SOCP_problem} at time $k$, and consider the closed-loop recursion
    \begin{equation}\label{eq:closed_loop_mpc_map}
        \boldsymbol{\eta}_{i,k+1} = \hat{\mathbf{H}}\boldsymbol{\eta}_{i,k} + \hat{\mathbf{G}}\boldsymbol{\xi}_{i,0|k}^{*}.
    \end{equation}
    The region of attraction is
    \begin{equation}\label{eq:region_X0}
        \begin{aligned}
            \mathcal{X}_0 = \{ \boldsymbol{\eta}\in\mathbb{R}^4 : \text{ if }\boldsymbol{\eta}_{i,0} & = \boldsymbol{\eta}, \text{ then } \\
            \boldsymbol{\eta}_{i,k+1} & = \hat{\mathbf{H}}\boldsymbol{\eta}_{i,k} + \hat{\mathbf{G}}\boldsymbol{\xi}_{i,0|k}^{*} \in \mathcal{F}_{i,k+1},\; \\
            \quad \forall k\in\mathbb{N} \}.
        \end{aligned}
    \end{equation}

%% file: section/SOCP_Reformulation_and_Main_Results.tex
\section{Computationally Tractable NMPC Design}\label{sec:reformulation}
    The previous section derived a conservative admissible set for predicted future stages. At the current stage, however, the measured state is known, so the physical wheel-speed limits can be enforced less conservatively through control barrier functions (CBFs). The idea is to keep each wheel speed inside its admissible interval while allowing the optimiser to trade off short-horizon command authority against barrier penalties, rather than inflating the feasible region using the same orientation-independent bounds as for $l\ge 1$.

    \begin{definition}[Zeroing Control Barrier Function \cite{ames_control_2019}]
        Let $h:\mathbb{R}^n \to \mathbb{R}$ be continuously differentiable and $\mathcal{C} := \{ \mathbf{x} \in \mathbb{R}^n \mid h(\mathbf{x}) \ge 0 \}$. For the control-affine system $\dot{\mathbf{x}} = \mathbf{f}(\mathbf{x}) + \mathbf{g}(\mathbf{x})\mathbf{u}$ with $\mathbf{u} \in \mathbb{U}$, $h$ is a zeroing CBF if there exists an extended class-$\mathcal{K}$ function $\alpha$ such that, for all $\mathbf{x} \in \mathcal{C}$,
        \begin{equation*}
            \sup_{\mathbf{u} \in \mathbb{U}} \bigl[ L_f h(\mathbf{x}) + L_g h(\mathbf{x}) \mathbf{u} + \alpha(h(\mathbf{x})) \bigr] \ge 0.
        \end{equation*}
        Any input $\mathbf{u}$ satisfying
        \begin{equation*}
            L_f h(\mathbf{x}) + L_g h(\mathbf{x}) \mathbf{u} + \alpha(h(\mathbf{x})) \ge 0,
        \end{equation*}
        where $L_f h,\, L_g h$ are the Lie derivatives of $h$, renders $\mathcal{C}$ forward invariant.
    \end{definition}

    For each wheel $j \in \{1,\, 2\}$, the wheel-speed limits $-\dot{\Phi}_{\max} \le \dot{\Phi}_{i,j} \le \dot{\Phi}_{\max}$ are encoded via two scalar barrier functions
    \begin{equation*}
        h_{1,j}(\mathbf{x}_i) = \dot{\Phi}_{\max} - \dot{\Phi}_{i,j}, \quad
        h_{2,j}(\mathbf{x}_i) = \dot{\Phi}_{i,j} + \dot{\Phi}_{\max},
    \end{equation*}
    with corresponding CBF conditions
    \begin{equation*}
        \begin{aligned}
            \dot h_{1,j}(\mathbf{x}_i, \boldsymbol{\eta}_i, \boldsymbol{\xi}_i) + \alpha_+ h_{1,j}(\mathbf{x}_i) &\ge 0, \\
            \dot h_{2,j}(\mathbf{x}_i, \boldsymbol{\eta}_i, \boldsymbol{\xi}_i) + \alpha_- h_{2,j}(\mathbf{x}_i) &\ge 0.
        \end{aligned}
    \end{equation*}
    Stacking the two wheels yields the vector inequalities
    \begin{equation*}
        -\alpha_- \mathbf{h}_2(\mathbf{x}_{i}) \le \boldsymbol{\gamma}_i(\mathbf{x}_{i}, \boldsymbol{\eta}_{i}, \boldsymbol{\xi}_{i}) \le \alpha_+ \mathbf{h}_1(\mathbf{x}_{i}),
    \end{equation*}
    where $\mathbf{h}_1,\, \mathbf{h}_2 \in \mathbb{R}^2$ collect the individual barriers, $\alpha_+,\alpha_->0$ are the upper and lower barrier gains, and
    \begin{equation}\label{eq:wheel_lie_derivative}
        \boldsymbol{\gamma}_i(\mathbf{x}_{i}, \boldsymbol{\eta}_{i}, \boldsymbol{\xi}_{i}) = \overline{\mathbf{M}}(\mathbf{q}_i)^{-1} \left(\overline{\mathbf{B}}_{\mathrm{sys}}\boldsymbol{\tau}_i - \overline{\mathbf{C}}(\mathbf{q}_i, \dot{\mathbf{q}}_i)\dot{\boldsymbol{\Phi}}_i\right),
    \end{equation}
    with $\boldsymbol{\tau}_i$ determined from~\eqref{eq:exact_constraint}.
    
    Problem $\mathcal{P}(i)$ remains intractable for real-time implementation due to the nonlinear, state-dependent constraints induced by the feedback-linearising map. We therefore replace the future-stage constraints by a computationally efficient SOCP-representable inner approximation. For predicted stages $l\geq 1$, the zero-order prediction model in Assumption~\ref{assum:const_vel} is used so that the predicted term $\ddot{\mathbf{h}}_{i,l|k}$ entering~\eqref{eq:exact_constraint} is set to zero. The path constraints $(\boldsymbol{\eta}_{i,l|k}, \boldsymbol{\xi}_{i,l|k}) \in \mathcal{Z}_{\mathrm{inner}}$ are imposed through the following conic constraints with shared normalised auxiliary variables $[\varsigma_{i,k}, \vartheta_{i,k}]^\top$:
    \begin{subequations}\label{eq:socp_path}
        \begin{align}
            & 0 \leq \varsigma_{i,k} \leq 1, \quad 0 \leq \vartheta_{i,k} \leq 1, \label{eq:socp_path_mult} \\
            & \left\| \begin{bmatrix} 2\vartheta_{i,k} \\ \varsigma_{i,k} - 1 \end{bmatrix} \right\|_2 \leq \varsigma_{i,k} + 1, \label{eq:socp_path_rot} \\
            & \|\mathbf{S}\boldsymbol{\eta}_{i,l|k} - \dot{\mathbf{h}}_{i,l|k}\|_2 \leq w_{\mathrm{const},i} \vartheta_{i,k}, \label{eq:socp_path_rate} \\
            & \|\boldsymbol{\xi}_{i,l|k}\|_2 \leq \tfrac{1}{c_i\sigma}(\tau_{\max} - \lambda_i w_{\mathrm{const},i}^2\varsigma_{i,k}), \label{eq:socp_path_xi}
        \end{align}
    \end{subequations}
    where $\mathbf{S} = [\mathbf{0}_{2\times2}, \mathbf{I}_2]$ extracts $\dot{\mathbf{e}}_i$ from $\boldsymbol{\eta}_i$.
    
    The constraint~\eqref{eq:socp_path_rot} is a rotated second-order cone equivalent to $\vartheta_{i,k}^2 \leq \varsigma_{i,k}$. Together with~\eqref{eq:socp_path_rate},
    \begin{equation*}
        \|\mathbf{S}\boldsymbol{\eta}_{i,l|k}
        - \dot{\mathbf{h}}_{i,l|k}\|_2^2
        \leq w_{\mathrm{const},i}^2\varsigma_{i,k}.
    \end{equation*}
    A shared $(\varsigma_{i,k},\vartheta_{i,k})$ couples the predicted modified error rate and cone radius across stages $l\ge 1$ and yields a conservative inner approximation. With $\rho_s,\rho_t\ge 0$, set
    \[
        J_{\mathrm{final}, i}(\boldsymbol{\eta}_{i, 0|k}, \hat{\boldsymbol{\Xi}}_{i, k}, \varsigma_{i,k}, \vartheta_{i,k}) = J_i + \rho_s \varsigma_{i,k} + \rho_t \vartheta_{i,k},
    \]
    so these auxiliary variables stay near one when the limits are slack. This regulariser augments~\eqref{eq:cost_function} without entering the stability argument in Section~\ref{sec:terminal_constraint_design}. The offline LMIs certify a decrease in the terminal cost under the projected terminal control law, so coupling all future inputs into a single second-order cone is unnecessary. The convex problem $\mathcal{P}_{\mathrm{convex}}(i)$ solved by robot $i$ at time $k$ is
    \begin{subequations}\label{eq:SOCP_problem}
        \begin{equation}
            \arg \min_{\hat{\boldsymbol{\Xi}}_{i, k}, \varsigma_{i,k}, \vartheta_{i,k}} \quad J_{\mathrm{final}, i}(\boldsymbol{\eta}_{i, 0|k}, \hat{\boldsymbol{\Xi}}_{i, k}, \varsigma_{i,k}, \vartheta_{i,k})
        \end{equation}
        \text{s.t.}
        \begin{align}
            & \boldsymbol{\eta}_{i, l+1|k} = \hat{\mathbf{H}}\boldsymbol{\eta}_{i, l|k} + \hat{\mathbf{G}}\boldsymbol{\xi}_{i, l|k}, \quad \forall\, l \in [0, N-1], \\
            & \boldsymbol{\tau}_{i, 0|k} = \boldsymbol{\tau}_{i}(\theta_{i, 0|k}, \boldsymbol{\eta}_{i, 0|k}, \boldsymbol{\xi}_{i, 0|k}), \\
            & \boldsymbol{\gamma}_{i, 0|k} = \boldsymbol{\gamma}_i(\mathbf{x}_{i, 0|k}, \boldsymbol{\eta}_{i, 0|k}, \boldsymbol{\xi}_{i, 0|k}), \\
            & \boldsymbol{\tau}_{\mathrm{lb}} \leq \boldsymbol{\tau}_{i, 0|k} \leq \boldsymbol{\tau}_{\mathrm{ub}}, \label{eq:linear_polytope_tau} \\
            & -\alpha_- \mathbf{h}_2(\mathbf{x}_{i, 0|k}) \leq \boldsymbol{\gamma}_{i, 0|k} \leq \alpha_+ \mathbf{h}_1(\mathbf{x}_{i, 0|k}), \label{eq:linear_polytope_gamma} \\
            & \eqref{eq:socp_path_mult}-\eqref{eq:socp_path_xi}, \quad \forall\, l \in [1,N-1],
        \end{align}
    \end{subequations}
    where $\boldsymbol{\tau}_i(\cdot)$ is the torque map~\eqref{eq:exact_constraint} and $\boldsymbol{\gamma}_i(\cdot)$ is the stacked wheel-acceleration map~\eqref{eq:wheel_lie_derivative}.
    At step $l=0$, we reduce conservatism by enforcing the exact physical torque and wheel-speed CBF constraints~\eqref{eq:linear_polytope_tau}--\eqref{eq:linear_polytope_gamma}, which are affine in the optimisation variables because all terms tied to the measured state at $k$ are fixed.

\section{Main Results}
    \par With the controller design and its convex reformulation established, we now state the main theoretical result of this paper.

    \begin{theorem}[\textbf{Closed-Loop Stability}]
    \label{theorem:formation_stability}
        Suppose Assumptions~\ref{assum:communication}–\ref{assum:CT_DT_stability} hold and $\boldsymbol{\eta}_{i,0} \in \mathcal{X}_0$ for each agent, where $\mathcal{X}_0 \subset \mathbb{R}^4$ is defined by~\eqref{eq:region_X0}.
        Let $\mathcal{V}$ denote the vertex set of $\mathcal{G}$ and define $\mathbf{P}_{i}^{\mathrm{ref}}(t) = \mathbf{P}_{\mathrm{vc}}(t) + \boldsymbol{\Delta}_i(t)$ for each $i \in \mathcal{V}$.
        Suppose that, for all $t \ge 0$ and all $i \in \mathcal{V}$, the inequalities
        \begin{equation}\label{eq:admissibility_conditions}
            \|\dot{\mathbf{P}}_{i}^{\mathrm{ref}}(t)\|_2 < \tfrac{w_{\mathrm{const}, i}}{g_i}, \quad \|\ddot{\mathbf{P}}_{i}^{\mathrm{ref}}(t)\|_2 < \tfrac{\tau_{\max} - \lambda_i w_{\mathrm{const}, i}^2}{c_i g_i \sigma},
        \end{equation}
        hold. Then, along the closed loop obtained by solving Problem~$\mathrm{P}_{\mathrm{convex}}(i)$ at each sampling instant, the following hold for all $t \ge 0$ and every $i \in \mathcal{V}$:
        \begin{enumerate}
            \item recursive feasibility of the optimisation problem,
            \item regional asymptotic stability of the formation error on $\mathcal{X}_0$,
            \item convergence of the Cartesian robot positions and velocities to their admissible reference trajectories.
        \end{enumerate}
    \end{theorem}

    \begin{proof}
        See Section~\ref{subsec:appendix_B}.
    \end{proof}

%% file: section/Simulation_Results.tex
\section{Simulation Results}
    \par We evaluate the SOCP reformulation against NMPC, Jacobian-linearised MPC (LMPC), and a non-convex feedback-linearised MPC baseline (FLMPC) in MATLAB on an Intel Core~i7 machine with 16\,GB RAM. NMPC and FLMPC use IPOPT, LMPC uses qpOASES for the quadratic subproblems, and the proposed controller uses ECOS~\cite{ecos} as the SOCP backend. Non-convex FLMPC solves the original Problem~P$(i)$ in~\eqref{eq:nonconvex_OCP}; all other tuning parameters (horizon, sampling time, and comparable weights) are matched as closely as the differing problem structures allow so that differences reflect formulation rather than deliberate unfairness.

    \subsection{Setup}
        Three identical WMRs use $m=4.5$\,kg, $J_B=0.057$\,kg\,m$^2$, $r=0.05$\,m, $b=0.125$\,m, and $D=0.11$\,m, with $\tau_{\max}=0.25$\,Nm and $\dot{\Phi}_{\max}=20.0$\,rad/s (Assumption~\ref{assum:well-posed_params}). We consider five cluttered scenarios that progressively increase obstacle density while keeping the formation task otherwise unchanged, to stress collision avoidance along the virtual-centre path without overriding the torque-level contention between agents. The agents communicate over an all-to-all graph with leader pinning,
        \begin{equation*}
            \mathcal{A} =
            \begin{bmatrix}
            0 & 1 & 1\\ 1 & 0 & 1\\ 1 & 1 & 0
            \end{bmatrix},
            \qquad
            \mathcal{B} = \operatorname{diag}(1,0,0),
        \end{equation*}
        and triangular offsets in the virtual-centre body frame
        \begin{equation*}
            \bar{\boldsymbol{\Delta}} =
            \begin{bmatrix}
            0.5 & -0.25 & -0.25\\
            0 & -\tfrac{\sqrt{3}}{4} & \tfrac{\sqrt{3}}{4}
            \end{bmatrix}.
        \end{equation*}
        A repulsive potential of the form in~\cite{ge_new_2000} builds a collision-free virtual-centre reference $(\mathbf{P}_{\mathrm{vc}},\alpha_{\mathrm{vc}})$ and inertial formation offsets $\boldsymbol{\Delta}_i(t)$; the velocity command is saturated and differentiated with margin $\beta=0.95$ so the resulting $\mathbf{P}_i^{\mathrm{ref}}$ satisfy~\eqref{eq:admissibility_conditions}. An open-source implementation is available.\footnote{\raggedright Repository: \url{https://github.com/FHL-08/TAROS26_Submission}}

    \pgfdeclareimage[width=0.45\textwidth]{Formation_Algorithm}{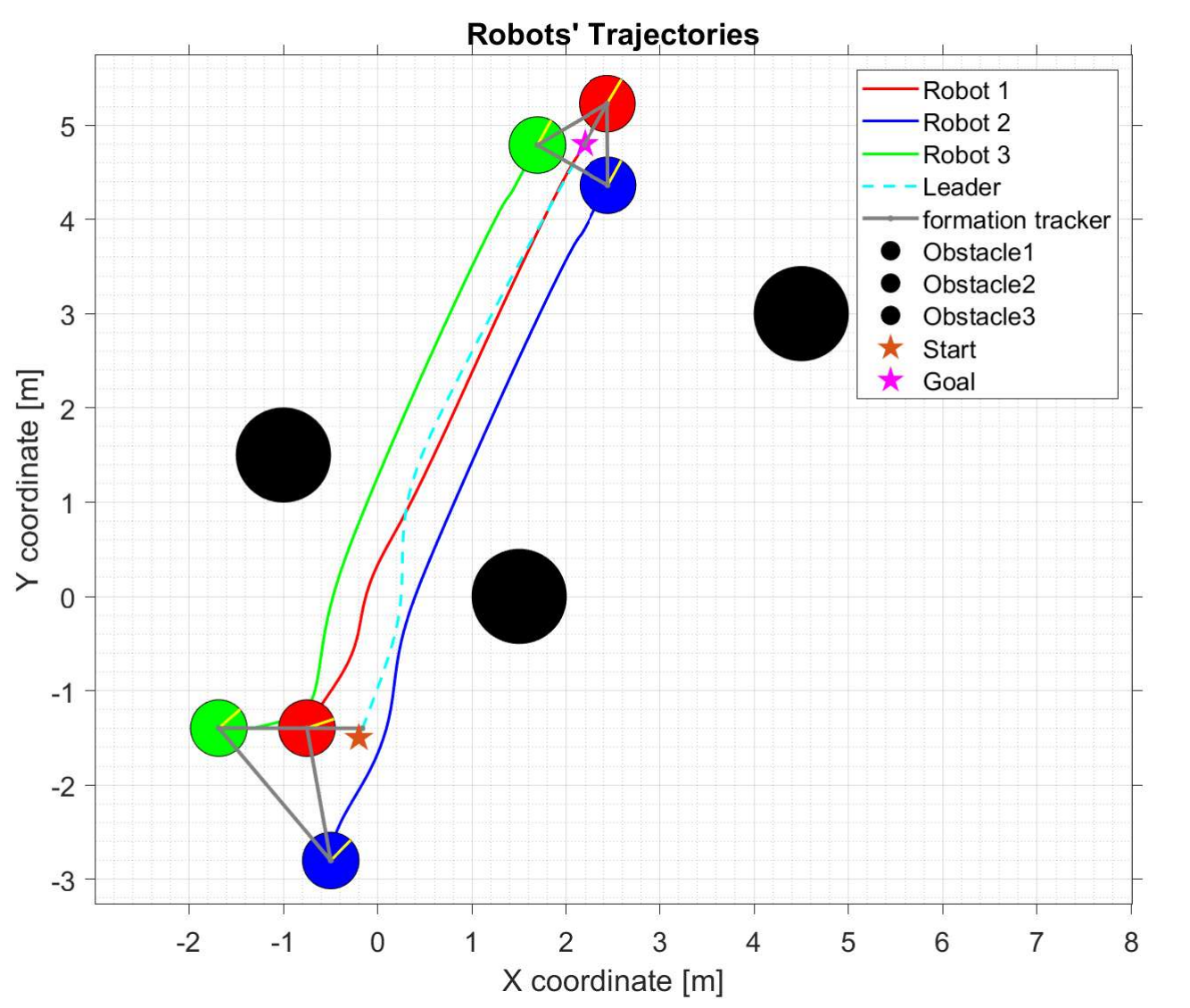}
    \begin{figure}[!t]
        \centering
        \begin{minipage}{0.45\textwidth}
            \centering
            \pgfuseimage{Formation_Algorithm}
        \end{minipage}
        \caption{Formation control (scenario 2) with the proposed SOCP-based NMPC.}
        \label{fig:Formation Algorithm}
        \vspace{0.75\baselineskip}
    \end{figure}

    \subsection{Results}
        \par Table~\ref{tab:performance_comparison} summarises five obstacle-density scenarios. Settling time is the first instant at which the maximum pairwise formation error falls below $0.065$\,m and remains below that threshold thereafter; torque oscillation is measured by the RMS second difference of the wheel torques (ripple).

        \par LMPC attains the lowest per-step solve time ($\sim$$0.045$\,ms) but is slowest to settle ($4.80$\,s on average) and exhibits the largest RMS formation error and torque ripple. NMPC reduces the RMS error to $3.797$\,m at $\sim$$40$\,ms per step. Non-convex FLMPC delivers the strongest tracking ($3.738$\,m) with $2.28$\,s average settling at $\sim$$21$\,ms. The proposed SOCP trades off conservatism for speed: $2.98$\,s settling and $3.966$\,m RMS error (better than LMPC, more conservative than NMPC/FLMPC), mean solve time $1.058$\,ms ($\sim$$19.7\times$ / $38\times$ faster than FLMPC/NMPC), and the lowest torque ripple ($0.0155$\,Nm). Input limits were satisfied in all runs. Taken together, the metrics align with the expectation that convex inner approximations sacrifice some tracking accuracy relative to NMPC yet recover most of the computational advantage of structured conic optimisation.

    \begin{table*}[!t]
    \centering
    \caption{Five-scenario comparison of LMPC, NMPC, non-convex FLMPC, and the proposed SOCP (mean columns).}
    \label{tab:performance_comparison}
    \small
    \setlength{\tabcolsep}{4.2pt}
    \begin{tabular}{@{}llcccccc@{}}
        \toprule
        \textbf{Controller} & \textbf{Metrics} & \textbf{Scen. 1} & \textbf{Scen. 2} & \textbf{Scen. 3} & \textbf{Scen. 4} & \textbf{Scen. 5} & \textbf{Mean} \\
        \midrule

        \multirow{4}{*}{\textbf{LMPC}}
        & Solver Time [ms] & 0.0450 & 0.0443 & 0.0448 & 0.0447 & 0.0471 & 0.0452 \\
        & Settling Time [s] & 4.5 & 4.4 & 4.2 & 4.3 & 6.6 & 4.8 \\
        & Torque Osc. [Nm] & 0.0233 & 0.0249 & 0.0296 & 0.0258 & 0.0254 & 0.0258 \\
        & RMS Error [m] & 3.9491 & 3.9466 & 3.9417 & 3.9620 & 4.2039 & 4.0007 \\
        \midrule

        \multirow{4}{*}{\textbf{NMPC}}
        & Solver Time [ms] & 35.6044 & 37.4330 & 40.8650 & 40.4288 & 46.5280 & 40.1718 \\
        & Settling Time [s] & 3.7 & 3.7 & 3.8 & 3.7 & 6.4 & 4.26 \\
        & Torque Osc. [Nm] & 0.0241 & 0.0249 & 0.0239 & 0.0241 & 0.0248 & 0.0244 \\
        & RMS Error [m] & 3.7312 & 3.7309 & 3.7701 & 3.7611 & 3.9927 & 3.7972 \\
        \midrule

        \multirow{4}{*}{\textbf{Nonconvex FLMPC}}
        & Solver Time [ms] & 19.5617 & 19.2249 & 21.9047 & 20.8644 & 22.6516 & 20.8415 \\
        & Settling Time [s] & 2.6 & 2.3 & 2.2 & 2.2 & 2.1 & 2.28 \\
        & Torque Osc. [Nm] & 0.0227 & 0.0189 & 0.0237 & 0.0231 & 0.0234 & 0.0224 \\
        & RMS Error [m] & 3.7097 & 3.7261 & 3.6421 & 3.6770 & 3.9365 & 3.7383 \\
        \midrule

        \multirow{4}{*}{\parbox{1.35cm}{\textbf{Proposed\\(SOCP)}}}
        & Solver Time [ms] & 1.0070 & 1.0325 & 1.0774 & 1.0745 & 1.0968 & 1.0576 \\
        & Settling Time [s] & 2.9 & 2.9 & 2.9 & 2.9 & 3.3 & 2.98 \\
        & Torque Osc. [Nm] & 0.0122 & 0.0125 & 0.0162 & 0.0155 & 0.0209 & 0.0155 \\
        & RMS Error [m] & 3.9012 & 3.9343 & 3.9408 & 3.9260 & 4.1254 & 3.9655 \\
        \bottomrule
    \end{tabular}
    \vspace{-0.4em}
\end{table*}

%% file: section/Conclusion.tex
\section{Conclusion}
    \par We presented a distributed torque-level MPC framework for differential-drive formation control that combines consensus-based tracking with a two-stage feedback linearisation of the wheel dynamics. The ideal state-dependent torque and wheel-acceleration constraints were conservatively inner-approximated by a second-order cone programme solved locally by each agent, while torque and wheel-speed limits at the current stage were kept tight through affine inequalities derived from the exact feedback map and zeroing control barrier conditions. Stability of the discretised consensus error was analysed without a hard terminal set on the prediction horizon: offline LMIs yield a quadratic terminal penalty compatible with the SOCP $\|\boldsymbol{\xi}\|_2$ restrictions and a regional sector bound on the auxiliary feedback, and radial projection of the nominal terminal feedback onto that bound enters only in the shifted-horizon construction in the proof.

    \par Numerical experiments in five cluttered environments compared the proposed controller with nonlinear MPC, Jacobian-linearised MPC, and a non-convex feedback-linearised benchmark. The SOCP formulation delivered order-of-magnitude reductions in per-step solve time relative to the nonlinear schemes, improved formation settling relative to linear MPC, and the smoothest aggregate torque-ripple profile in the reported metrics, at the price of additional conservatism in the tracking error. Future work includes analysing the framework under delays and packet loss, coupling richer barrier certificates directly into the cone programme, and validating the torque-level controller on hardware.

%% file: section/Appendix.tex
\section{Appendix}\label{sec: appendix}
    \subsection{Proof of Lemma~\ref{lemma:valid_linearisation}}\label{subsec:appendix_A}
    From the dynamics and the two-stage linearisation, $\mathbf{g}_e(\mathbf{x}_i)$ can be defined by the following expression:
    \begin{equation*}
        \mathbf{g}_e(\mathbf{x}_i) = g_i \frac{r}{2b}\mathbf{R}(\theta_i)\begin{bmatrix}
                b & b \\
                D & -D
            \end{bmatrix}.
    \end{equation*}
    $\mathbf{R}(\theta_i) \in \mathrm{SO}(2)$; hence the determinant of the decoupling matrix is $\operatorname{det}(\mathbf{g}_e(\mathbf{x}_i)) = -\frac{r^2 g_i^2 D}{2b}$. Under Assumptions~\ref{assum:communication} and ~\ref{assum:well-posed_params}, $\operatorname{det}(\mathbf{g}_e(\mathbf{x}_i)) \neq 0, \ \forall \mathbf{x}_i \in \mathbb{X}$, therefore $\mathbf{g}_e(\mathbf{x}_i)$ is nonsingular, and as a result, the feedback linearisation always remains valid.
    \hfill$\blacksquare$

    \subsection{Proof of Theorem~\ref{theorem:formation_stability}}\label{subsec:appendix_B}

    We prove the three statements in the order stated in the theorem: recursive feasibility of $\mathcal{P}_{\mathrm{convex}}(i)$ along the closed loop, regional asymptotic stability of the formation error $\boldsymbol{\eta}_{i,k}$ on $\mathcal{X}_0$, and convergence of each robot's Cartesian position and velocity to the admissible references $(\mathbf{P}_i^{\mathrm{ref}},\dot{\mathbf{P}}_i^{\mathrm{ref}})$.

    \textit{Recursive feasibility.}
    By construction, $\mathcal{X}_0$ in~\eqref{eq:region_X0} collects initial errors for which $\mathcal{P}_{\mathrm{convex}}(i)$ remains feasible at every sampling instant along the recursion~\eqref{eq:closed_loop_mpc_map}. Relative to terminal-set MPC~\cite{mayne_constrained_2000,limon_enlarging_2005}, enlarging the feasible set by omitting $\boldsymbol{\eta}_{i,N|k}\in\mathcal{X}_f$ typically expands $\mathcal{F}_{i,k}$ in~\eqref{eq:feasible_set_k}. Under the strict reference bounds~\eqref{eq:admissibility_conditions}, the stage-$l = 0$ polytopes~\eqref{eq:linear_polytope_tau}--\eqref{eq:linear_polytope_gamma} retain slack, and the auxiliary variables $(\varsigma_{i,k},\vartheta_{i,k})$ in~\eqref{eq:socp_path_mult}--\eqref{eq:socp_path_xi} can be readjusted at each $k$.

    Let $V_i^*(k)$ denote the optimal value of the SOCP objective~\eqref{eq:cost_function} for Problem~\eqref{eq:SOCP_problem} (ignoring the nonnegative penalties on $(\varsigma_{i,k},\vartheta_{i,k})$). Given an optimal solution at time $k$, shift the optimal input sequence one step forward and append $\pi_{\mathcal{Z}}\!\bigl(\mathbf{K}\boldsymbol{\eta}_{i,N|k}^{*}\bigr)$ as the final predicted input, where $\mathbf{K}$ comes from Section~\ref{sec:terminal_constraint_design} and $\pi_{\mathcal{Z}}$ is~\eqref{eq:radial_projection} with radius matched to the $\|\boldsymbol{\xi}_{i,l|k}\|_2$ bound in~\eqref{eq:socp_path_xi}. This produces
    \begin{equation*}
        \tilde{\boldsymbol{\Xi}}_{i,k+1}
        = \bigl\{\boldsymbol{\xi}^*_{i,1|k},\ldots,\boldsymbol{\xi}^*_{i,N-1|k},
        \pi_{\mathcal{Z}}\!\bigl(\mathbf{K}\boldsymbol{\eta}^*_{i,N|k}\bigr)\bigr\}.
    \end{equation*}
    Because $\pi_{\mathcal{Z}}$ satisfies the $\|\boldsymbol{\xi}\|_2$ upper bound in~\eqref{eq:socp_path_xi} when its radius is tied to the shared auxiliary variable $\varsigma_{i,k}$, that appended input satisfies the same second-order cone restriction as the earlier stages. Suitable $(\varsigma_{i,k+1},\vartheta_{i,k+1})$ therefore exist so that the shifted prefix, dynamics, and path inequalities remain jointly feasible at $k{+}1$. Hence the optimisation stays recursively feasible for all $k\in\mathbb{N}$ whenever $\boldsymbol{\eta}_{i,0}\in\mathcal{X}_0$.

    \textit{Regional asymptotic stability of the formation error.}
    Feasibility of the offline LMIs~\eqref{eq:lmi_offline_P} and~\eqref{eq:lmi_ellipsoid} implies the one-step inequality~\eqref{eq:V_decrease_sproc} along the linear prediction model~\eqref{eq:model_prediction} for $\boldsymbol{\xi}_k=\pi_{\mathcal{Z}}(\mathbf{K}\boldsymbol{\eta}_k)$ and the regional sector bound~\eqref{eq:sector}. The region of attraction $\mathcal{X}_0$ is defined as the set of initial errors for which the $N$-step optimal state prediction terminates in the region where the auxiliary control condition $\|\mathbf{F}\boldsymbol{\eta}_{i,N|k}^*\|_2 \le R$ holds. Consequently, the projected terminal law does not increase the value of the tail stage cost relative to the unconstrained gain $\mathbf{K}$ certified offline.

    Combining this terminal inequality with the standard telescoping identity for the shifted horizon~\cite{mayne_constrained_2000} yields, for the shifted candidate,
    \[
        \begin{aligned}
        J_i(\tilde{\boldsymbol{\Xi}}_{i,k+1}) - V_i^*(k)
        &\le -\ell_s\!\bigl(\boldsymbol{\eta}_{i,0|k}^*,\boldsymbol{\xi}_{i,0|k}^*\bigr) \\
        &= -\bigl\|\boldsymbol{\eta}_{i,0|k}^*\bigr\|_{\mathbf{Q}}^2-\bigl\|\boldsymbol{\xi}_{i,0|k}^*\bigr\|_{\mathbf{U}}^2,
        \end{aligned}
    \]
    which is strictly negative on sampling instants where the stage cost $\ell_s$ is nonzero. Optimality of~\eqref{eq:SOCP_problem} at $k{+}1$ gives $V_i^*(k+1)\le J_i(\tilde{\boldsymbol{\Xi}}_{i,k+1})$; chained with the display above, $V_i^*(k)$ strictly decreases along nontrivial trajectories and acts as a Lyapunov function on $\mathcal{X}_0$. Standard discrete-time MPC arguments therefore imply $\boldsymbol{\eta}_{i,k}\to\mathbf{0}$ for every initial condition in $\mathcal{X}_0$.

    \textit{Convergence of Cartesian positions and velocities.}
    Lemma~\ref{lemma:valid_linearisation} links the linearised coordinates to the physical Cartesian states. With $\mathbf{P}^{\mathrm{ref}}=\mathbf{P}_{\mathrm{vc}}\mathbf{1}_n^\top+\boldsymbol{\Delta}$ and the stacked consensus error $\mathbf{e}$ as in the main text,
    \[
        \mathbf{e}=(\mathbf{P}-\mathbf{P}^{\mathrm{ref}})\boldsymbol{\mathcal{H}}^\top
        +(\mathbf{P}^{\mathrm{ref}}-\boldsymbol{\Delta})\boldsymbol{\mathcal{H}}^\top
        -\mathbf{P}_{\mathrm{vc}}(\mathbf{1}_n^\top\boldsymbol{\mathcal{B}}).
    \]
    Since $\boldsymbol{\mathcal{H}}=\boldsymbol{\mathcal{L}}+\boldsymbol{\mathcal{B}}$ and each row of the Laplacian $\boldsymbol{\mathcal{L}}$ sums to zero, $\boldsymbol{\mathcal{L}}\mathbf{1}_n=\mathbf{0}$. Thus
    $(\mathbf{P}^{\mathrm{ref}}-\boldsymbol{\Delta})\boldsymbol{\mathcal{H}}^\top
    =\mathbf{P}_{\mathrm{vc}}\mathbf{1}_n^\top\boldsymbol{\mathcal{H}}^\top
    =\mathbf{P}_{\mathrm{vc}}(\mathbf{1}_n^\top\boldsymbol{\mathcal{B}})$, and the affine terms cancel:
    \[
        \mathbf{e}=(\mathbf{P}-\mathbf{P}^{\mathrm{ref}})\boldsymbol{\mathcal{H}}^\top .
    \]
    Because $\boldsymbol{\mathcal{H}}$ is constant and nonsingular under Assumptions~\ref{assum:communication}--\ref{assum:static_network}, $\mathbf{e}\to\mathbf{0}$ implies $\mathbf{P}\to\mathbf{P}^{\mathrm{ref}}$. Differentiating gives $\dot{\mathbf{e}}=(\dot{\mathbf{P}}-\dot{\mathbf{P}}^{\mathrm{ref}})\boldsymbol{\mathcal{H}}^\top$, so $\dot{\mathbf{e}}\to\mathbf{0}$ implies $\dot{\mathbf{P}}\to\dot{\mathbf{P}}^{\mathrm{ref}}$ (continuous-time limits via Assumption~\ref{assum:CT_DT_stability}). The wheel-to-Cartesian map is
    \begin{equation*}
        \mathbf{T}=\frac{1}{rD}\begin{bmatrix}D & b\\ D & -b\end{bmatrix},
    \end{equation*}
    which is nonsingular under Assumption~\ref{assum:well-posed_params}. With $\dot{\boldsymbol{\Phi}}_i=\mathbf{T}\mathbf{R}(\theta_i)^\top\dot{\mathbf{P}}_i$, the bound $\|\dot{\boldsymbol{\Phi}}_i-\dot{\boldsymbol{\Phi}}_i^{\mathrm{ref}}\|_2\le\|\mathbf{T}\|_2\|\dot{\mathbf{P}}_i-\dot{\mathbf{P}}_i^{\mathrm{ref}}\|_2$ follows because $\mathbf{R}(\theta_i)\in \mathrm{SO}(2)$. The heading remains bounded in $\Theta$, with $\dot{\theta}_i=\frac{r}{2b}[1,-1]\dot{\boldsymbol{\Phi}}_i$. This completes the Cartesian convergence claim and the proof of Theorem~\ref{theorem:formation_stability}.
    \hfill$\blacksquare$